\documentclass[aps,prd,twocolumn,superscriptaddress]{revtex4-2}

\usepackage{lmodern}           
\usepackage{microtype}         

\usepackage{amsmath}           
\usepackage{amssymb}           
\usepackage{amsfonts}          
\usepackage{mathtools}         
\usepackage{mathrsfs}          
\usepackage{amsthm}            
\usepackage{bm}                
\usepackage{tensor}            
\usepackage{stmaryrd}          

\usepackage{graphicx}          
\usepackage{caption}           
\usepackage{subcaption}        
\usepackage{tikz}              
\usetikzlibrary{arrows.meta}    

\usepackage{array}             
\usepackage{booktabs}          
\usepackage{makecell}          
\usepackage{dcolumn}           

\usepackage{xcolor}            
\usepackage{soul}              
\usepackage{enumitem}          

\usepackage[toc,page]{appendix} 
\usepackage[hidelinks]{hyperref}
\usepackage{orcidlink}         

\theoremstyle{plain}

\theoremstyle{remark}
\newtheorem{definition}{Definition}     

\newcommand{\dd}{\mathrm{d}}           
\newcommand{\Ree}{\mathfrak{R}}         
\newcommand{\Imm}{\mathfrak{I}}         
\newcommand{\W}{\mathcal W}             

\newcommand{\s}{\mathfrak{s}}                  
\newcommand{\schdual}{\widetilde{\mathfrak{s}}} 
\newcommand{\al}{\alpha_0}                     

\AddToHook{shipout/before}{%
    \pdfpageattr{/Rotate 0}%
    \ifnum\value{page}<\getpagerefnumber{tab:catalogue}\relax
    \else
        \ifnum\value{page}>\getpagerefnumber{tab:catalogue:end}\relax
        \else
            \pdfpageattr{/Rotate 90}%
        \fi
    \fi
}

\definecolor{gravblue}{HTML}{235671}     
\definecolor{twistgold}{HTML}{9B4C2D}    
\definecolor{panelbg}{HTML}{F1F5F6}      
\definecolor{panelborder}{HTML}{D1DEE3}  

\tikzset{
    form arrow/.style={
        -{Latex[length=2.1mm,width=1.5mm]},
        line width=.95pt
    },
    form panel/.style={
        draw=panelborder,
        fill=panelbg,
        rounded corners=5pt,
        align=center,
        inner sep=5pt
    }
}

\begin{document}

\title{Irreducible rank-two dual-rotation in stationary axisymmetric spacetimes}

\author{Leonel Bixano\,\orcidlink{0009-0009-5858-6466}}
    \email{Contact author: leonel.delacruz@cinvestav.mx}
\affiliation{Departamento de F\'{\i}sica, Centro de Investigaci\'on y de Estudios Avanzados del Instituto Politécnico Nacional, Av. Instituto Politécnico Nacional 2508, San Pedro Zacatenco, M\'exico 07360, CDMX.
}%

\date{\today}

\begin{abstract}
We study stationary axisymmetric spacetimes through the independence of the gravitation and dual twist of their Killing fields. Using the Ernst-like potentials, and the one-forms \(A,B,C\), we examine when their wedge product does not vanish identically in any fixed nonzero Killing direction and the solution admits a curved \((\xi,\bar\xi)\) construction with \(\sigma\ne0\) and independent auxiliary differentials. We refer to this property as irreducible rank-two dual-rotation.

We establish this property for the rotating Kerr--Newman--NUT family, the Lewis class of vacuum cylinders, and a semicylindrical Einstein--Maxwell solution. These three examples also follow from a common algebraic branch of Ernst-like potentials with different auxiliary subspace \((\xi,\bar\xi)\). In contrast, solutions constructed from one real harmonic \(\s\) fail the wedge condition in the corresponding Killing reduction. We apply this classification to several known Einstein--ModMax solutions and identify the Killing directions that exclude irreducible rank-two dual-rotation.
\end{abstract}

\maketitle

\section{Introduction}

A stationary metric can contain a mixed time–azimuth term \(\dd t\,\dd\varphi\) even in flat spacetime, so the appearance of such a term does not by itself imply local rotation. The twist of a Killing field \(K\) tests whether the field is hypersurface orthogonal. If its associated one-form can be written locally as \(K^\flat=u\,\dd v\) for real functions \(u\) and \(v\), then \(K^\flat\wedge\dd K^\flat=u\,\dd v\wedge\dd u\wedge\dd v=0\). Conversely, the Frobenius theorem guarantees such a local representation wherever \(K^\flat\ne0\) \cite{Wald:1984rg,Geroch:1970nt}. We use the term dual twist throughout for the one-form given by the Hodge dual of this three-form, with the sign fixed by our convention. A nonvanishing dual twist raises a separate question: is it independent of gravitation? Taub--NUT offers a simple example in which the temporal dual twist does not vanish, yet both gravitational one-forms are proportional to the same radial differential \cite{Taub:1950ez,Newman:1963yy}.

Ernst expressed the stationary vacuum and electrovacuum equations in terms of gravitational and electromagnetic potentials \cite{Ernst:1967wx,Ernst:1967by}. Geroch demonstrated that the Einstein equations admit a reduction along a Killing field \cite{Geroch:1970nt}. The Papapetrou solutions and Ehlers transformations also exhibit links between gravitation and the dual twist \cite{Cita:ExactSolutions}. Reducing the same spacetime along temporal and axial Killing fields yields distinct potentials \cite{Harrison:1968wue,Weinstein:1994bn,Chrusciel:2012jk}. Thus, gravitational one-forms that are independent in one Killing reduction need not be independent in another.

The approach introduced by Matos and collaborators for Einstein--Maxwell--dilaton gravity provides a construction that uses a single real harmonic function \(\s\) \cite{Matos:1994hm,Matos:1995my,Matos:2000za,Matos:2009rp,Matos:2010pcd,Matos:2000ai}. The unified Ernst-like formulation represents the gravitational, electromagnetic, and scalar sectors by the one-forms \(A,B,C\), respectively \cite{Bixano:2026xum}, but for a non-flat auxiliary subspace \((\xi,\Tilde{\xi})\). This framework was subsequently generalized to ModMax electrodynamics, and Refs. \cite{Bixano:2026ouq,Bixano:2026duf} clarified how the temporal and axial reductions are related. Refs. \cite{Bixano:2026xjg,Bixano:2026gjh,Bixano:2026uqk} identified several exact solutions that can be constructed from a single harmonic function. Even when their metric functions depend on both \(\s\) and its dual \(\schdual\), the gravitational and dual twist one-forms are still proportional to \(\dd\s\) in the associated Killing reduction. By contrast, the Kerr--Newman--NUT construction of Ref. \cite{Bixano:2026xum} lies in a curved two-dimensional space with \(\sigma\ne0\). The principal decomposition of the electromagnetic one-form \(B\), derived in Ref. \cite{Bixano:2026olh}, further links electromagnetic alignment to the wedge product \(B\wedge\bar B\) and makes it possible to distinguish such alignment from gravitational rank two.

Stationary solutions have been classified using harmonic maps and potential-space geometry \cite{Tanabe:1977ta,Matos:1994qv,Cita:ExactSolutions}. We show that the Kerr--Newman--NUT branch of Ernst-like potentials given in \cite{Bixano:2026xum} also yields the Lewis class of vacuum cylinders \cite{MFAdaSilva_1995} and a semicylindrical Einstein--Maxwell solution \cite{PWils_1984}. These solutions arise from different parameter choices and subspace \(\xi,\bar\xi\) but share irreducible rank-two rotation.

This distinction extends beyond black holes. The stationary vacuum Lewis solutions fall into two classes, Weyl and Lewis \cite{MFAdaSilva_1995}. The Weyl class has a locally static Killing direction, while the Lewis class contains solutions in which the gravitational field and the dual twist can be independent even though the metric depends on just one radial coordinate. A similar feature appears in the semicylindrical Einstein--Maxwell solutions of Wils and Van den Bergh: the metric functions can depend on the radial coordinate, while the electromagnetic potentials may also vary along the longitudinal coordinate \cite{PWils_1984}. These examples illustrate why counting the coordinates on which the metric depends does not suffice to establish the gravitational rank. We also examine the nonaccelerating Kerr--Newman--NUT family, of which Kerr, Kerr--Newman, and Kerr--NUT are special cases \cite{Bixano:2026xum}.

Known exact solutions of Einstein--ModMax theory include the charged Taub--NUT solution, accelerating black holes, static multiblack holes, swirling backgrounds, and rotating AdS black strings \cite{BallonBordo:2020jtw,Barrientos:2022bzm,Bokulic:2025usc,Barrientos:2024umq,Bakhtiarizadeh:2023mhk,Bixano:2026xjg,Bixano:2026gjh}. Several of these solutions can be obtained through a temporal or axial one-harmonic construction, even when the dual twist does not vanish. For the rotating black string, by contrast, one must consider a linear combination of the temporal and axial Killing fields with constant coefficients. Ortaggio also identified conditions under which certain non-null Einstein--Maxwell solutions carry over to conformally invariant nonlinear electrodynamics without altering the metric \cite{Ortaggio:2025sip}. Rotating Einstein--ModMax black holes have also been studied perturbatively in the rotation parameter \cite{Barrientos:2026dju}. Here, we focus exclusively on exact solutions.

We identify three cases: the dual twist vanishes, it is nonzero but dependent on the gravitational differential, or the gravitational and dual-twist one-forms are independent. In the third case, we ask whether the one-forms remain independent for every nonzero linear combination of the temporal and axial Killing fields with constant coefficients, and whether the solution permits a curved \((\xi,\bar\xi)\) construction with \(\sigma\ne0\). Together, these conditions define what we call irreducible rank-two rotation. The criterion imposes no assumptions about asymptotic flatness, horizon regularity, or the form of the electromagnetic field. We test it on the Kerr--Newman--NUT family, the Lewis vacuum cylinder, a semicylindrical Einstein--Maxwell representative, and the known Einstein--ModMax solutions listed in Table \ref{tab:catalogue}.

\section{Gravitation and dual-twist in the Ernst-like formulation}
\label{sec:forms}

Fix a Killing field \(K=c_t\partial_t+c_\varphi\partial_\varphi\), with real constants \(c_t,c_\varphi\) and commuting vector fields \(\partial_t,\partial_\varphi\). We restrict attention to a circular region, in which both Killing directions are orthogonal to a family of two-dimensional surfaces. We write \(\dd\) for the exterior derivative and \(D=(\partial_\rho,\partial_z)\) for the Weyl differential. In the reduced equations, \(D f\) is identified with the components of \(\dd f\). In particular, \(\dd f_K\) is a one-form, whereas \(\dd A_K\) is a two-form. The one-form associated to \(K\) is \(K^\flat=g(K,\cdot)\), and \({}^\star\) denotes the Hodge dual with respect to the spacetime metric. In Weyl coordinates, we choose the orientation \(\dd t\wedge\dd\rho\wedge\dd z\wedge\dd\varphi>0\) and make the following definitions:
\begin{align}
     f_K&=-g(K,K),\qquad \tau_K=-{}^\star(K^\flat\wedge\dd K^\flat),\notag\\
     \W_K&=\dd f_K\wedge\tau_K .
     \label{eq:W}
\end{align}
Here \(\tau_K\) denotes the dual-twist one-form associated with \(K\), obtained from the Hodge dual of the three-form \(K^\flat\wedge\dd K^\flat\). The sign of \(f_K\) is retained also for a spacelike direction. On a patch with \(f_K\ne0\),
\begin{equation}
     A_K=\frac{\dd f_K-i\tau_K}{2f_K},\qquad
     A_K\wedge\bar A_K=\frac{i}{2f_K^2}\W_K .
     \label{eq:Awedge}
\end{equation}
Expanding the wedge product gives \((\dd f_K-i\tau_K)\wedge(\dd f_K+i\tau_K)=2i\,\dd f_K\wedge\tau_K\), which establishes the second equality. The real and imaginary parts of \(A_K\) are \(\Ree(A_K)=\dd f_K/(2f_K)\) and \(\Imm(A_K)=-\tau_K/(2f_K)\), respectively. We define the gravitational--dual-twist rank, hereafter referred to as the gravitational rank, as the dimension of their real span. Hence, for the chosen \(K\), \(\W_K\ne0\) implies gravitational rank two. When the wedge product vanishes, the rank is one if at least one of the two one-forms is nonzero, and zero if both vanish. The full rank of the Ernst-like potentials also includes the real and imaginary parts of \(B\) and the scalar one-form \(C\).

\begin{figure}[tbp]
\centering
\begin{tikzpicture}[x=1cm,y=1cm,font=\small]
 \filldraw[fill=panelbg,draw=panelborder,rounded corners=3pt] (0,0) rectangle (2.72,1.67);
 \filldraw[fill=panelbg,draw=panelborder,rounded corners=3pt] (2.96,0) rectangle (5.68,1.67);
 \node[font=\small\bfseries] at (1.36,1.42) {Dependent};
 \node[font=\small\bfseries] at (4.32,1.42) {Independent};
 \draw[form arrow,gravblue] (.29,.78)--(2.36,.78) node[above] {\(\dd f_K\)};
 \draw[form arrow,twistgold] (.29,.78)--(1.38,.78) node[above] {\(\tau_K\)};
 \fill[gravblue] (.29,.78) circle (1.2pt);
 \fill[gravblue!17] (3.35,.64)--(4.67,.64)--(5.15,1.09)--(3.83,1.09)--cycle;
 \draw[gravblue!55,densely dashed] (4.67,.64)--(5.15,1.09)--(3.83,1.09);
 \draw[form arrow,gravblue] (3.35,.64)--(4.67,.64) node[right] {\(\dd f_K\)};
 \draw[form arrow,twistgold] (3.35,.64)--(3.83,1.09) node[left] {\(\tau_K\)};
 \fill[gravblue] (3.35,.64) circle (1.2pt);
 \node at (1.36,.29) {\(\W_K=0\)};
 \node at (4.32,.29) {\(\W_K\ne0\)};
\end{tikzpicture}
\caption{Gravitation and twist for one fixed Killing field. A nonzero wedge means that the two one-forms are independent at the point.}
\label{fig:wedge}
\end{figure}
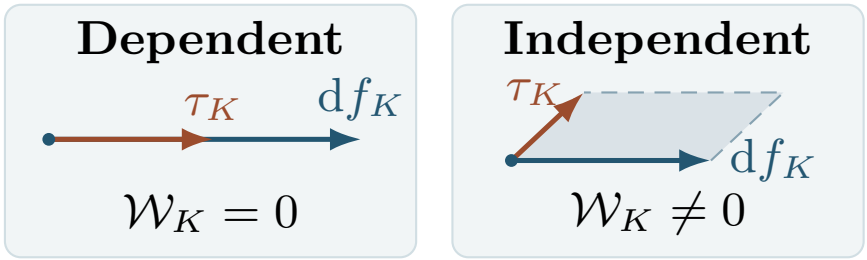

For the temporal reduction, on a patch where \(f=f_{\partial_t}>0\), the dual-twist one-form is \(\tau=\dd\epsilon-\psi\dd\chi\). Here \(\epsilon\) is the dual-twist potential, while \(\psi\) and \(\chi\) are the electric and dual magnetic potentials, respectively. The scalar potential is \(\kappa=e^{-\al\phi}\), where \(\phi\) is the scalar field and \(\al\) its coupling constant. Following Refs. \cite{Bixano:2026xum,Bixano:2026ouq,Bixano:2026xjg,Bixano:2026gjh}, the Ernst-like one-forms are

\begin{align}
     A&=\frac{\dd f-i(\dd\epsilon-\psi\dd\chi)}{2f},\notag\\
     B&=-\frac{1}{2\sqrt f}\left[\kappa\sqrt w\,\dd\psi-\frac{i}{\kappa\sqrt w}\bigl(\dd\chi+\kappa^2v\,\dd\psi\bigr)\right],\notag\\
     C&=-\frac{\dd\kappa}{\kappa}.
     \label{eq:ABC}
\end{align}
The ModMax coefficients are \(w=\cosh\gamma+\sinh\gamma\cos\Theta\) and \(v=\sinh\gamma\sin\Theta\). Here \(\gamma\) is the ModMax deformation parameter and \(\Theta\) is the phase of \(\mathcal F+i\mathcal G\), with \(\mathcal F=F_{\mu\nu}F^{\mu\nu}\) and \(\mathcal G=F_{\mu\nu}{}^\star F^{\mu\nu}\) for the electromagnetic field \(F\). We recover the Maxwell theory using \(w=1,\ v=0\).

Because \(\dd\psi\wedge\dd\psi=0\), the term \(\kappa^2v\,\dd\psi\) makes no contribution to \(\dd\psi\wedge(\dd\chi+\kappa^2v\,\dd\psi)\). The reciprocal factors \(\kappa\sqrt w\) and \(1/(\kappa\sqrt w)\) cancel, leaving
\begin{equation}
     B\wedge\bar B=\frac{i}{2f}\,\dd\psi\wedge\dd\chi .
     \label{eq:Bwedge}
\end{equation}
Using \(\dd\tau=-\dd\psi\wedge\dd\chi\) to take the exterior derivative of \(A=(\dd f-i\tau)/(2f)\), we obtain
\begin{equation}
     \dd A=\frac{i}{2f^2}\dd f\wedge\tau+\frac{i}{2f}\dd\psi\wedge\dd\chi=A\wedge\bar A+B\wedge\bar B .
     \label{eq:dA}
\end{equation}
Equation \eqref{eq:Awedge} provides a test for the gravitational rank, while \eqref{eq:Bwedge} tests whether the electromagnetic differentials are independent.

The Plebański--Demiański (PD) ansatz also gives a straightforward interpretation of the electromagnetic exterior product. Using the principal coordinates \((p,q)\) of Ref. \cite[Sec. III H, Eqs. (53)--(56)]{Bixano:2026olh}, we express \(B\) as \(B=B_p\,\dd p+B_q\,\dd q\) and definig \(B_\pm=B_p\pm iB_q\). The auxiliary operator introduced in that reference defines the two chiral projections \(\Pi_\pm\). Explicitly,
\begin{align}
     \Pi_-B&=\tfrac12 B_-(\dd p+i\dd q),\notag\\
     \Pi_+B&=\tfrac12 B_+(\dd p-i\dd q),\notag\\
     B\wedge\bar B&=\frac{i}{2}(|B_+|^2-|B_-|^2)\dd p\wedge\dd q .
     \label{eq:alignment}
\end{align}
The final identity follows from the vanishing of the wedge product of either projection with the complex conjugate of the other. From the definition of \(B_\pm\), we also have \(|B_+|^2+|B_-|^2=2(|B_p|^2+|B_q|^2)\). Therefore, Eq. \eqref{eq:alignment} can be written as
\begin{equation}
    B\wedge\bar B=i(|B_p|^2+|B_q|^2-|B_-|^2)\dd p\wedge\dd q.
    \label{eq:alignmentwedge}
\end{equation}
In Ref. \cite{Bixano:2026olh}, we showed that electromagnetic alignment in the regular Maxwell principal domain is equivalent to \(B_-=0\). Hence, for a nonzero electromagnetic field,
\[
    B_-=0\quad\Longleftrightarrow\quad
    B\wedge\bar B=i(|B_p|^2+|B_q|^2)\dd p\wedge\dd q.
\]
Thus, electromagnetic alignment corresponds to the maximum positive coefficient of the wedge product for a fixed value of \(|B_p|^2+|B_q|^2\). However, the condition \(B\wedge\bar B\ne0\) alone does not imply electromagnetic alignment, since it only requires \(|B_+|\ne|B_-|\). In particular, the charged members of the Kerr--Newman--NUT family satisfy \(B_-=0\) and \(A\wedge\bar A\ne0\), showing that electromagnetic alignment is compatible with gravitational rank two.

\section{One real harmonic}\label{sec:harmonic}

Let \(\s\) be a nonconstant real harmonic function on the Weyl plane, with \(D=(\partial_\rho,\partial_z)\) and \(D(\rho D\s)=\partial_\rho(\rho\partial_\rho\s)+\partial_z(\rho\partial_z\s)=0\). If the Ernst-like potentials of a given Killing reduction depend only on \(\s\), a prime denotes differentiation with respect to \(\s\), and
\[
    \dd f_K=f_K'(\s)\dd\s,\quad
    \tau_K=(\epsilon_K'-\psi_K\chi_K')\dd\s .
\]
Consequently,
\begin{equation}
    \W_K=f_K'(\epsilon_K'-\psi_K\chi_K')\dd\s\wedge\dd\s=0.
    \label{eq:harmonic}
\end{equation}
Therefore, the gravitation and dual twist are not independent, and the gravitational rank is at most one, regardless of the particular form of the harmonic function \(\s\).

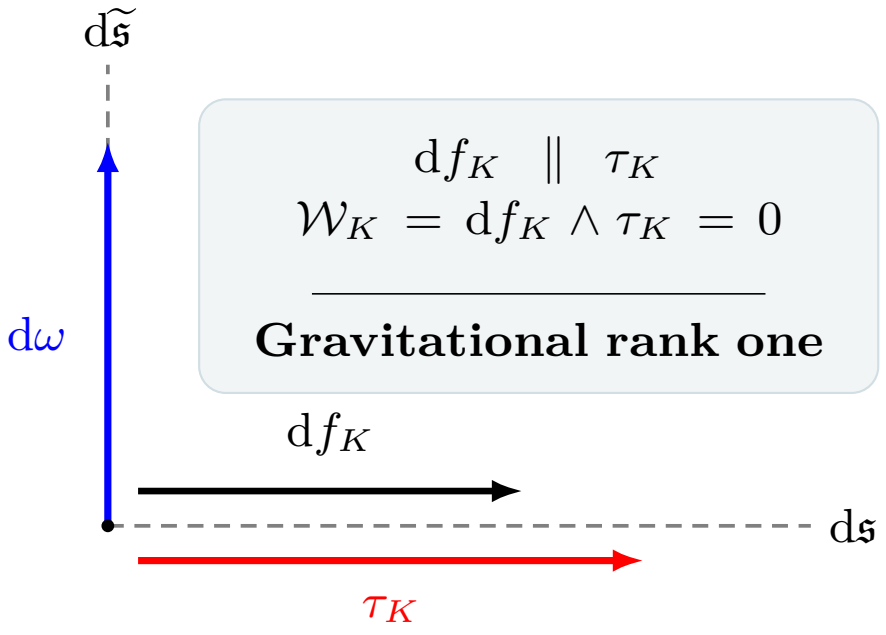
\begin{figure}[tbp]
\centering
\begin{tikzpicture}[x=1cm,y=1cm,font=\small]

    \draw[gray,densely dashed,line width=.7pt]
        (0,0) -- (4.65,0) node[right,black] {\(\dd\s\)};

    \draw[gray,densely dashed,line width=.7pt]
        (0,0) -- (0,3.05) node[above,black] {\(\dd\schdual\)};

    \draw[form arrow,black,line width=1.25pt]
        (.20,.23) -- (2.75,.23)
        node[midway,above=3pt] {\(\dd f_K\)};

    \draw[form arrow,red,line width=1.35pt]
        (.20,-.23) -- (3.55,-.23)
        node[midway,below=3pt] {\(\tau_K\)};

    \draw[form arrow,blue,line width=1.35pt]
        (0,0) -- (0,2.55)
        node[midway,left=4pt] {\(\dd\omega\)};

    \fill[black] (0,0) circle (1.2pt);

    \node[
        form panel,
        fill=gravblue!6,
        text width=4cm,
        inner sep=7pt
    ] at (2.85,1.85)
    {
        \(\dd f_K\parallel\tau_K\)\\[1pt]
        \(\W_K=\dd f_K\wedge\tau_K=0\)\\[1pt]
        \rule{3cm}{.3pt}\\[1pt]
        \textbf{Gravitational rank one}
    };

\end{tikzpicture}
\caption{In a one-harmonic reduction, \(\dd f_K\) and \(\tau_K\) are proportional to \(\dd\s\), whereas \(\dd\omega\) may be proportional to \(\dd\schdual\). The gravitational--dual-twist wedge vanishes, giving rank one wherever the gravitational one-forms do not both vanish.}
\label{fig:harmonic}
\end{figure}

However, the reconstruction of the metric functions may involve the dual harmonic \(\schdual\), defined by \(D\schdual=-\rho(\partial_z\s,-\partial_\rho\s)\), see Refs. \cite{Bixano:2026xum,Bixano:2026ouq,Bixano:2026duf}. The tilde operator acting on one-forms is defined by \(\widetilde{\dd\rho}=-\dd z\) and \(\widetilde{\dd z}=\dd\rho\). For the temporal reduction, the relation \(\tau_{\partial_t}=-(f^2/\rho)\widetilde{\dd\omega}\) gives
\begin{equation}
    \dd\omega=-\frac{\epsilon'-\psi\chi'}{f^2}\dd\schdual.
    \label{eq:harmonicomega}
\end{equation}
Thus, even when \(\dd f\) and \(\dd\omega\) are independent, both \(\dd f\) and \(\tau_{\partial_t}\) remain proportional to \(\dd\s\). Figure \ref{fig:harmonic} shows that the dependence of \(\omega\) on the dual harmonic does not give rise to gravitational rank two.

Several exact solutions admitting a one-harmonic construction were we identified in Refs. \cite{Bixano:2026xum,Bixano:2026duf,Bixano:2026xjg,Bixano:2026gjh}. These include Schwarzschild, Reissner--Nordström, Taub--NUT, their ModMax counterparts, the collinear extremal ModMax multiblack holes, and the dilatonic ModMax solution of Ref. \cite{Bixano:2026uqk}. Equation \eqref{eq:harmonic} directly gives \(\W_{\partial_t}=0\) for their temporal reductions. Similarly, the axial one-harmonic constructions of the ModMax swirling background and the Schwarzschild exterior in a swirl give \(\W_{\partial_\varphi}=0\) \cite{Astorino:2022aam,Barrientos:2024umq,Bixano:2026gjh}. Thus, these solutions can have nonzero twist without exhibiting irreducible rank-two dual rotation.

The static Melvin, Schwarzschild--Melvin--ModMax and dyonic ModMax C-metric solutions are also excluded, since their temporal and axial twists vanish \cite{Barrientos:2024umq,Barrientos:2022bzm}. In these cases, a one-harmonic construction is not required to establish the vanishing of the gravitational--dual-twist wedge.

\section{Irreducible rank-two rotation}\label{sec:criterion}

\begin{definition}\label{def:rotation}
The rotation is irreducible rank two in the Killing plane on an open region \(U\) if the gravitation and dual twist satisfy
\begin{equation}
     \W_K=\dd f_K\wedge\tau_K\not\equiv0\quad\text{on }U
     \label{eq:definition}
\end{equation}
for every fixed Killing field \(K=c_t\partial_t+c_\varphi\partial_\varphi\), with real constants \((c_t,c_\varphi)\ne(0,0)\), and the Ernst-like potentials admit a curved \((\xi,\bar\xi)\) construction with \(\sigma\ne0\) and \(\dd\xi\wedge\dd\bar\xi\not\equiv0\) on \(U\).
\end{definition}

The first condition establishes gravitational rank two for each fixed Killing direction wherever its associated wedge is nonzero. If a nonzero constant combination of the Killing fields gives \(\W_K\equiv0\) on \(U\), the rotation is not irreducible rank two. An invertible constant change of the Killing basis leaves the set of directions unchanged. Moreover, for any nonzero real constant \(c\), we have \(f_{cK}=c^2f_K\) and \(\tau_{cK}=c^2\tau_K\), so that
\[
     \W_{cK}=c^4\W_K,\qquad A_{cK}=A_K,
\]
where the second identity holds on patches with \(f_K\ne0\). Thus, the condition does not depend on the normalization of the Killing field.

The second condition refers to the curved construction of the Ernst-like potentials introduced in Ref. \cite{Bixano:2026xum}, where \(\xi,\bar\xi\) satisfy
\begin{equation}
     \frac{D(\rho D\xi)}{\rho}=-\frac{2\sigma\bar\xi}{1-\sigma\xi\bar\xi}(D\xi)^2,
     \label{eq:curved}
\end{equation}
and its complex conjugate. Here, \((D\xi)^2=D\xi\cdot D\xi\), where the dot denotes the bilinear product on the Weyl plane, and \(\sigma\) parametrizes the auxiliary metric \(\dd\xi\,\dd\bar\xi/(1-\sigma\xi\bar\xi)^2\). Both \(\sigma\ne0\) and \(\dd\xi\wedge\dd\bar\xi\not\equiv0\) must be verified.

Following the notation of Ref. \cite{Bixano:2026xum}, on a patch with \(f_K\ne0\) and \(\dd\xi\wedge\dd\bar\xi\ne0\), we express the \(A\) one-form and its complex conjugate as
\begin{align}
     A_K&=x_1\dd\xi+x_2\dd\bar\xi,\notag\\
     \bar A_K&=\bar x_2\dd\xi+\bar x_1\dd\bar\xi,
     \label{eq:AKprojection}
\end{align}
where \(x_1,x_2\) are functions of \(\xi,\bar\xi\). Taking the wedge product gives
\begin{equation}
     A_K\wedge\bar A_K=(|x_1|^2-|x_2|^2)\dd\xi\wedge\dd\bar\xi.
     \label{eq:AKprojectionwedge}
\end{equation}
Using Eq. \eqref{eq:Awedge}, we obtain
\begin{equation}
     \W_K=-2if_K^2(|x_1|^2-|x_2|^2)\dd\xi\wedge\dd\bar\xi.
     \label{eq:Wprojection}
\end{equation}
Therefore, on such a patch,
\begin{equation}
     \W_K\ne0\quad\Longleftrightarrow\quad |x_1|^2\ne|x_2|^2.
     \label{eq:rankprojection}
\end{equation}
Specifically, the gravitational rank equals two if exactly one of the coefficients is zero. When neither coefficient vanishes, the rank depends on their magnitudes. This lets us work directly within the space of Ernst-like potentials.

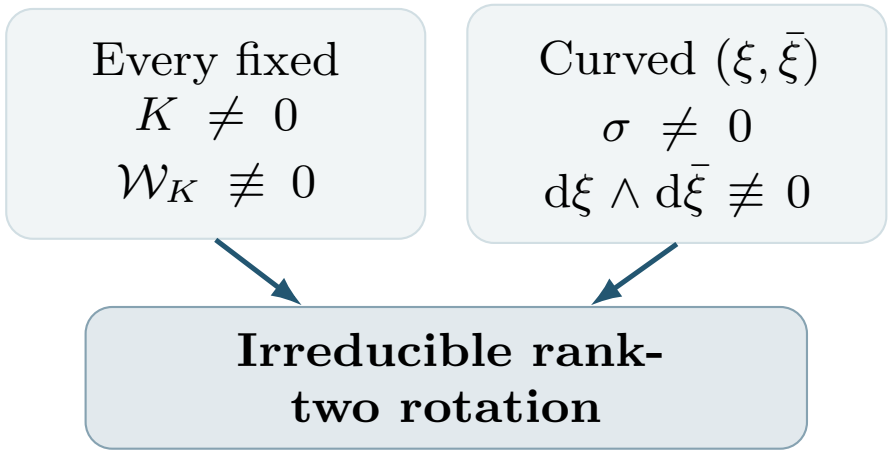
\begin{figure}[tbp]
\centering
\begin{tikzpicture}[x=1cm,y=1cm,font=\small]
 \node[form panel,text width=2.42cm,minimum height=1.52cm] (w) at (0,0) {Every fixed \(K\ne0\)\\[2pt]\(\W_K\not\equiv0\)};
 \node[form panel,text width=2.42cm,minimum height=1.52cm] (s) at (3.05,0) {Curved \((\xi,\bar\xi)\)\\[2pt]\(\sigma\ne0\)\\[2pt]\(\dd\xi\wedge\dd\bar\xi\not\equiv0\)};
 \node[form panel,fill=gravblue!13,draw=gravblue!55,text width=4.42cm,font=\small\bfseries] (done) at (1.525,-1.68) {Irreducible rank-two rotation};
 \draw[form arrow,gravblue] (w.south) -- ([xshift=-.95cm]done.north);
 \draw[form arrow,gravblue] (s.south) -- ([xshift=.95cm]done.north);
\end{tikzpicture}
\caption{Irreducible rank-two rotation requires the gravitational--dual-twist wedge not to vanish identically in any fixed Killing direction, together with the curved construction. A nonzero temporal wedge alone is not sufficient.}
\label{fig:criterion}
\end{figure}

Equation \eqref{eq:definition} permits the gravitational--dual-twist wedge to vanish at isolated points. The rotation fails to have irreducible rank two only if some fixed nonzero Killing field \(K\) satisfies \(\W_K\equiv0\) throughout \(U\). The two conditions in Definition \ref{def:rotation} are depicted in Figure \ref{fig:criterion}.

If explicit expressions for the Ernst-like potentials are unavailable for a particular Killing direction, we work directly with the metric. Within a circular region, \(K^\flat=g(K,\partial_t)\dd t+g(K,\partial_\varphi)\dd\varphi\). Using the definitions in Sec. \ref{sec:forms},
\begin{equation}
     \W_K=-\dd f_K\wedge{}^\star(K^\flat\wedge\dd K^\flat).
     \label{eq:metricW}
\end{equation}
Since \(\dd f_K\) and \(\tau_K\) are both quadratic in \(c_t,c_\varphi\), the coefficient of \(\W_K\) is a homogeneous polynomial of degree four in these constants. The formula remains valid where \(f_K=0\), even though \(A_K\) is undefined at those points. Definition \ref{def:rotation} assumes neither asymptotic flatness nor the presence of a horizon.

\subsection{The Kerr--Newman--NUT family}\label{sec:kerr}

We consider the Kerr--Newman--NUT family in the curved construction of Ref. \cite[Sec. 6.2]{Bixano:2026xum}. Here, \(\mathcal M=l_1+il_2\) combines the geometric mass \(l_1>0\) and the NUT parameter \(l_2\), while \(Q_0=q_0+ip_0\) combines the electric and magnetic charges. The momentum per unit of geometric mass is \(a\), and
\begin{equation}
    \sigma^{-1}=\mathcal M\bar{\mathcal M}-Q_0\bar Q_0,\qquad L^2=\sigma^{-1}-a^2.
    \label{eq:kerrxi}
\end{equation}
For the regular branch with \(a\ne0\) and \(L>0\), the auxiliary construction of Ref. \cite{Bixano:2026xum} satisfies Eq. \eqref{eq:curved} and its conjugate, with \(\sigma\ne0\) and
\begin{equation}
    \dd\xi\wedge\dd\bar\xi\ne0.
    \label{eq:kerrwedge}
\end{equation}
On a regular patch where \(f>0\), the gravitational potential and the Ernst-like one-forms are
\begin{align}
    f&=\frac{\xi\bar\xi-\sigma^{-1}}{(\xi+\mathcal M)(\bar\xi+\bar{\mathcal M})},\notag\\
    A&=\frac{\mathcal M\bar\xi+\sigma^{-1}}{(\xi+\mathcal M)(\xi\bar\xi-\sigma^{-1})}\dd\xi,\notag\\
    B&=\frac{Q_0\,\dd\bar\xi}{\sqrt f\,(\bar\xi+\bar{\mathcal M})^2},\qquad C=0.
    \label{eq:kerrABC}
\end{align}
For the temporal reduction, Eq. \eqref{eq:kerrABC} gives \(x_1\not\equiv0\) and \(x_2=0\). Therefore, using Eq. \eqref{eq:AKprojectionwedge},
\begin{equation}
    A\wedge\bar A=|x_1|^2\dd\xi\wedge\dd\bar\xi\not\equiv0.
    \label{eq:kerrAwedge}
\end{equation}
This establishes gravitational rank two in the temporal reduction. For the charged members, Eq. \eqref{eq:kerrABC} also gives \(B\wedge\bar B\not\equiv0\), consistently with their electromagnetic alignment discussed in Ref. \cite{Bixano:2026olh}.

Establishing irreducibility also requires examining each fixed \(K=c_t\partial_t+c_\varphi\partial_\varphi\). If \(c_\varphi=0\) and \(c_t\ne0\), then \(A_K=A\). If \(c_\varphi\ne0\), the Weyl metric yields
\begin{align}
    f_K&=f(c_t-c_\varphi\omega)^2-\frac{c_\varphi^2\rho^2}{f},\notag\\
    A_K&=\frac{\dd f_K}{2f_K}+\frac{if_K}{2c_\varphi\rho}
    \widetilde{\dd\left[\frac{f(c_t-c_\varphi\omega)}{f_K}\right]},
    \label{eq:knutAK}
\end{align}
on a patch with \(f_K\ne0\). The second equality follows from the one-form
\[
     K^\flat={}-f(c_t-c_\varphi\omega)(\dd t-\omega\dd\varphi)+\frac{c_\varphi\rho^2}{f}\dd\varphi,
\]
since its wedge with its exterior derivative is
\[
     K^\flat\wedge\dd K^\flat=-\frac{f_K^2}{c_\varphi}\dd t\wedge\dd\left[\frac{f(c_t-c_\varphi\omega)}{f_K}\right]\wedge\dd\varphi.
\]
With our choice of orientation, the spacetime dual yields Eq. \eqref{eq:knutAK}. The metric functions appearing in this equation may be expressed solely in the auxiliary subspace as
\begin{align}
    \Sigma&=(\xi+\mathcal M)(\bar\xi+\bar{\mathcal M}),\notag\\
    P&=a^2+\frac{(\xi-\bar\xi)^2}{4},\qquad Q=\frac{(\xi+\bar\xi)^2}{4}-L^2,\notag\\
    \rho^2&=\frac{PQ}{a^2},\qquad
    \omega=-\frac{1}{a}\left\{\frac{P}{f}+\left[\frac{i}{2}(\xi-\bar\xi)-l_2\right]^2\right\},
    \label{eq:knutmetricxi}
\end{align}
where a constant local change of the Killing basis fixes the additive constant in \(\omega\). The quantities \(P,Q,\Sigma\) are purely algebraic expressions in \(\xi,\bar\xi\). Written in terms of the auxiliary differentials, the dual operator from Sec. \ref{sec:harmonic} satisfies
\[
    \frac{\widetilde{\dd\xi}}{\rho}=-\frac{ia}{2}\left(\frac{\dd\xi-\dd\bar\xi}{P}+\frac{\dd\xi+\dd\bar\xi}{Q}\right).
\]
Using this identity and its conjugate in Eq. \eqref{eq:knutAK}, the difference of the squared moduli of the two projections becomes
\begin{align}
    |x_1|^2-|x_2|^2={}&\frac{a}{4c_\varphi}\left\{\frac{f_{K,\xi}+f_{K,\bar\xi}}{P}
    (\partial_\xi+\partial_{\bar\xi})\right.\notag\\
    &\left.-\frac{f_{K,\xi}-f_{K,\bar\xi}}{Q}(\partial_\xi-\partial_{\bar\xi})\right\}
    \frac{f(c_t-c_\varphi\omega)}{f_K}.
    \label{eq:knutprojections}
\end{align}
Multiplying by \(\Sigma^4PQf_K^2\) yields an exact polynomial in \(\xi,\bar\xi\). Indeed, both \(\Sigma f_K\) and \(\Sigma f(c_t-c_\varphi\omega)\) are polynomials, with leading homogeneous terms given, respectively, by
\[
    -\frac{c_\varphi^2}{16a^2}\xi\bar\xi(\xi^2-\bar\xi^2)^2 \quad ,\quad \frac{c_\varphi}{4a}(\xi^2-\bar\xi^2)(\bar{\mathcal M}\xi-\mathcal M\bar\xi).
\]
Using the quotient rule in Eq. \eqref{eq:knutprojections}, we obtain the homogeneous component of degree seventeen,
\begin{align}
    &\frac{c_\varphi^4}{2048a^4}(\xi\bar\xi)^2(\xi^2-\bar\xi^2)^5 (\mathcal M\bar\xi^3-\bar{\mathcal M}\xi^3).
    \label{eq:knutcoeff}
\end{align}
Since \(\mathcal M\ne0\), \(a\ne0\), and the auxiliary differentials are independent, the polynomial is not identically zero when \(c_\varphi\ne0\). Moreover, the leading term of \(\Sigma f_K\) guarantees that \(f_K\not\equiv0\). Hence, for each fixed nonzero \(K\), \(|x_1|^2-|x_2|^2\) does not vanish identically on its regular non-null patches, and Eq. \eqref{eq:AKprojectionwedge} establishes
\[
    A_K\wedge\bar A_K\not\equiv0.
\]
Combined with \(\sigma\ne0\) and Eq. \eqref{eq:kerrwedge}, this establishes that the Kerr--Newman--NUT family exhibits irreducible rank-two rotation on the branch under consideration. The Kerr--Newman, Kerr--NUT, and Kerr solutions all arise as special cases of this construction \cite{Kerr:1963ud,Newman:1965my,Bixano:2026xum}. For \(a=0\), both the temporal gravitational differential and the dual twist are proportional to the same radial differential, so the irreducibility condition is no longer satisfied.

\subsection{The Lewis vacuum cylinder}\label{sec:lewis}

For the Einstein vacuum theory with vanishing cosmological constant, we have \(B=C=0\) and locally \(\tau=\dd\epsilon\). The gravitational--dual-twist equations reduce to
\begin{align}
     \rho^{-1}D(\rho A)&=A\cdot(A-\bar A),\notag\\
     \dd A&=A\wedge\bar A.
     \label{eq:vacuum}
\end{align}
We use the vacuum sector of the algebraic construction in Eq. \eqref{eq:kerrABC}. Taking \(Q_0=0\) and choosing the auxiliary normalization \(\mathcal M=1\), we recover \(\sigma=1\) and
\begin{align}
     f&=\frac{\xi\bar\xi-1}{(1+\xi)(1+\bar\xi)},\notag\\
     A&=\frac{1+\bar\xi}{(1+\xi)(\xi\bar\xi-1)}\dd\xi,\qquad B=C=0.
     \label{eq:lewisprojectionSol}
\end{align}
The normalization used here applies to the auxiliary construction rather than to the physical mass of the cylindrical solution. The relation \(\dd\epsilon=if(A-\bar A)\) then yields the corresponding dual-twist potential:
\begin{equation}
     \epsilon=\frac{i(\xi-\bar\xi)}{(1+\xi)(1+\bar\xi)}.
     \label{eq:lewispotentials}
\end{equation}
These expressions satisfy Eq. \eqref{eq:vacuum} for any solution of \(\xi,\bar\xi\) satisfying Eq. \eqref{eq:curved} with \(\sigma=1\). Furthermore, since \(x_2=0\), Eq. \eqref{eq:AKprojectionwedge} gives
\begin{equation}
     A\wedge\bar A=\frac{\dd\xi\wedge\dd\bar\xi}{(1-\xi\bar\xi)^2}.
     \label{eq:vacwedge}
\end{equation}
Thus, the gravitational rank is two wherever the auxiliary differentials are independent.

Instead of the prolate Kerr solution \(\xi_{\rm {Kerr}}=Lx-iay\), we now take the cylindrical solution
\begin{align}
     \xi&=\frac{1+\rho\cos u-imz}{1-\rho\cos u+imz},\notag\\
     \bar\xi&=\frac{1+\rho\cos u+imz}{1-\rho\cos u-imz},\notag\\
     u&=m\log(\rho/L),
     \label{eq:vacxi}
\end{align}
where \(m\ne0\) and \(L>0\). Equations \eqref{eq:lewisprojectionSol} and \eqref{eq:lewispotentials} give
\[
     f=\rho\cos u,\qquad \epsilon=mz.
\]
Since \(f_{,\rho}=\cos u-m\sin u\), we have \(f(f_{,\rho\rho}+f_{,\rho}/\rho)-f_{,\rho}^2=-m^2\). Also, \(\epsilon_{,zz}=0\) and \(Df\cdot D\epsilon=0\). These relations verify Eq. \eqref{eq:vacuum} and, through Eq. \eqref{eq:lewisprojectionSol}, the auxiliary equation \eqref{eq:curved} with \(\sigma=1\). The gravitational one-form becomes
\[
     A=\frac{(1-m\tan u)\dd\rho-im\sec u\dd z}{2\rho}.
\]
The expressions \(\dd f=(\cos u-m\sin u)\dd\rho\) and \(\tau=m\dd z\) show that the gravitational--dual-twist wedge product is not identically zero. It then follows from Eq. \eqref{eq:vacwedge} that \(\dd\xi\wedge\dd\bar\xi\not\equiv0\) as well.

Up to constant normalization factors, the metric reconstruction formulas in Ref. \cite{Bixano:2026xum} yield
\[
     \omega=\tan u,\qquad
     e^{2k}=\left(\frac{\rho}{L}\right)^{(1-m^2)/2}\cos u.
\]
The temporal-axial sector of the reconstructed metric then takes the form
\begin{equation}
     \rho[-\cos u\,\dd t^2+2\sin u\,\dd t\,\dd\varphi+\cos u\,\dd\varphi^2].
     \label{eq:lewis}
\end{equation}
Locally, this metric belongs to the Lewis class of stationary cylindrical vacuum solutions \cite{MFAdaSilva_1995}.

For an arbitrary fixed Killing field \(K=c_t\partial_t+c_\varphi\partial_\varphi\), Eqs. \eqref{eq:lewis} and \eqref{eq:W} give
\[
\begin{aligned}
     f_K&=\rho[(c_t^2-c_\varphi^2)\cos u-2c_tc_\varphi\sin u],\notag\\
     \tau_K&=m(c_t^2+c_\varphi^2)\dd z.
\end{aligned}
\]
It follows that, on any patch where \(f_K\ne0\),
\begin{equation}
     A_K\wedge\bar A_K=
     \frac{im(c_t^2+c_\varphi^2)f_{K,\rho}}{2f_K^2}
     \dd\rho\wedge\dd z.
     \label{eq:lewisAwedge}
\end{equation}
Differentiating \(f_K\) with respect to \(\rho\) gives
\[
\begin{aligned}
     f_{K,\rho}&=(c_t^2-c_\varphi^2-2mc_tc_\varphi)\cos u\notag\\
     &\quad-[m(c_t^2-c_\varphi^2)+2c_tc_\varphi]\sin u.
\end{aligned}
\]
Squaring the two coefficients and adding them gives \((1+m^2)(c_t^2+c_\varphi^2)^2\). Because \(m\ne0\), \(\cos u\) and \(\sin u\) are linearly independent on any radial interval. Thus, for every nonzero constant pair \((c_t,c_\varphi)\), neither \(f_K\) nor \(f_{K,\rho}\) can vanish identically, and consequently neither can \(\W_K\).

Together with \(\sigma=1\) and the independence of the auxiliary differentials, this establishes irreducible rank-two rotation for the Lewis class, even though the metric functions depend only on \(\rho\). In contrast, the Weyl class admits a locally hypersurface-orthogonal Killing field \cite{Costa:2019loe}, for which \(\tau_K=0\), and therefore does not satisfy Definition \ref{def:rotation}.

\subsection{A semicylindrical Einstein--Maxwell solution}\label{sec:semicylinder}

We now apply the algebraic construction of Eq. \eqref{eq:kerrABC} to the sector defined by \(\mathcal M=0\) and \(Q_0=-1\). This choice of parameters applies to the branch potential solution, not to the prolate Kerr--Newman--NUT spacetime. Substituting these values into \(\sigma^{-1}=\mathcal M\bar{\mathcal M}-Q_0\bar Q_0\) yields \(\sigma=-1\), and hence we find
\[
\begin{aligned}
     f&=\frac{1+\xi\bar\xi}{\xi\bar\xi},\notag\\
     A&=-\frac{\dd\xi}{\xi(1+\xi\bar\xi)},\notag\\
     B&=-\frac{\dd\bar\xi}{\sqrt f\,\bar\xi^2},\qquad C=0.
\end{aligned}
\]
For this sector, it is convenient to use the auxiliary variables
\begin{equation}
     \xi=\frac{1}{\bar\xi_{\rm S}},\qquad
     \bar\xi=\frac{1}{\xi_{\rm S}}.
     \label{eq:semiauxchange}
\end{equation}
Indeed, this change preserves the auxiliary metric,
\begin{equation}
     \frac{\dd\xi\,\dd\bar\xi}{(1+\xi\bar\xi)^2}
     =\frac{\dd\xi_{\rm S}\,\dd\bar\xi_{\rm S}}{(1+\xi_{\rm S}\bar\xi_{\rm S})^2},
\end{equation}
so that the auxiliary equation \eqref{eq:curved} retains its form with \(\sigma=-1\). Substituting Eq. \eqref{eq:semiauxchange} into the one-forms gives
\begin{align}
     f&=1+\xi_{\rm S}\bar\xi_{\rm S},\notag\\
     A&=\frac{\xi_{\rm S}}{1+\xi_{\rm S}\bar\xi_{\rm S}}\dd\bar\xi_{\rm S},\notag\\
     B&=\frac{\dd\xi_{\rm S}}{\sqrt{1+\xi_{\rm S}\bar\xi_{\rm S}}},\qquad C=0.
     \label{eq:semiABC}
\end{align}
Integrating the definitions of the Ernst-like one-forms, we obtain
\begin{align}
     \psi&=-(\xi_{\rm S}+\bar\xi_{\rm S}),\qquad \kappa=1,\notag\\
     \chi&=-i(\xi_{\rm S}-\bar\xi_{\rm S}),\qquad \epsilon=\tfrac12\psi\chi.
     \label{eq:semipotentials}
\end{align}
Thus, in the auxiliary variables \(\xi_{\rm S},\bar\xi_{\rm S}\), we have \(x_1=0\), \(x_2\not\equiv0\), and therefore
\begin{align}
     A\wedge\bar A&=-\frac{\xi_{\rm S}\bar\xi_{\rm S}}{(1+\xi_{\rm S}\bar\xi_{\rm S})^2}\dd\xi_{\rm S}\wedge\dd\bar\xi_{\rm S},\notag\\
     B\wedge\bar B&=\frac{\dd\xi_{\rm S}\wedge\dd\bar\xi_{\rm S}}{1+\xi_{\rm S}\bar\xi_{\rm S}}.
     \label{eq:semiwedges}
\end{align}
Thus, the gravitational and electromagnetic wedges do not vanish at any point where \(\xi_{\rm S}\ne0\) and the auxiliary differentials are independent. Equation \eqref{eq:semiauxchange} shows how the two projections of \(A\) are interchanged.

As in the Lewis solution, we now consider a cylindrical solution of the auxiliary variables, i.e.
\[
     \xi_{\rm S}=\tan u\,e^{ijz},\qquad
     \bar\xi_{\rm S}=\tan u\,e^{-ijz},
\]
where \(j>0\) and \(u=u(\rho)\). In terms of the original variable in Eq. \eqref{eq:kerrABC}, the solution reads \(\xi=\cot u\,e^{ijz}\). Inserting this expression into Eq. \eqref{eq:curved} with \(\sigma=-1\), but in this occasion using the weyl coordinates, yields
\begin{equation}
     u''+\frac{u'}{\rho}=\frac{j^2}{4}\sin(4u),
     \label{eq:semiode}
\end{equation}
where the prime denotes differentiation with respect to \(\rho\). The auxiliary wedge is
\begin{equation}
     \dd\xi_{\rm S}\wedge\dd\bar\xi_{\rm S}=-2ij\tan u\sec^2u\,u'\dd\rho\wedge\dd z,
\end{equation}
which is nonzero wherever \(\tan u\,u'\ne0\). Consequently, the temporal reduction has gravitational rank two.

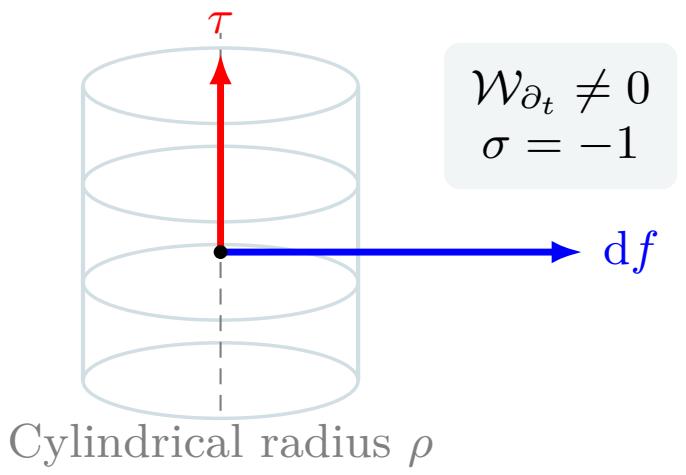
\begin{figure}[tbp]
\centering
\begin{tikzpicture}[x=1cm,y=1cm,font=\small]
 \foreach \y in {0,0.65,1.3,1.95}{\draw[panelborder,line width=.65pt] (1.15,\y) ellipse (.91 and .25);}
 \draw[panelborder,line width=.8pt] (.24,0)--(.24,1.95) (2.06,0)--(2.06,1.95);
 \draw[gray,densely dashed] (1.15,-.2)--(1.15,2.3);
 \draw[form arrow,blue,line width=1.3pt] (1.15,.85)--(3.55,.85) node[right] {\(\dd f\)};
 \draw[form arrow,red,line width=1.3pt] (1.15,.85)--(1.15,2.17) node[above] {\(\tau\)};
 \fill[black] (1.15,.85) circle (1.3pt);
 \node[align=center,fill=panelbg,rounded corners=3pt,inner sep=5pt] at (3.4,1.75) {\(\W_{\partial_t}\ne0\)\\$\sigma=-1$};
 \node[gray] at (1.15,-.43) {Cylindrical radius \(\rho\)};
\end{tikzpicture}
\caption{In the semicylindrical Einstein–Maxwell solution, the gravitational differential is radial and the dual twist longitudinal. Although the metric functions depend only on \(\rho\), the temporal reduction has gravitational rank two wherever both one-forms are nonzero.}
\label{fig:semicyl}
\end{figure}

Using this solution in Eqs. \eqref{eq:semiABC} and \eqref{eq:semipotentials}, the corresponding potentials become
\[
\begin{aligned}
     f&=\sec^2u,\qquad \epsilon=\tfrac12\psi\chi,\notag\\
     \psi&=-2\tan u\cos(jz),\notag\\
     \chi&=2\tan u\sin(jz).
\end{aligned}
\]
The gravitational differential and dual twist are
\[
     \dd f=2\sec^2u\tan u\,u'\dd\rho,\qquad
     \tau=2j\tan^2u\dd z.
\]
Hence, even though the gravitational potential is a function of \(\rho\) alone, the dual twist is oriented longitudinally, as shown in Fig. \ref{fig:semicyl}.

Applying the metric reconstruction equations from Ref. \cite{Bixano:2026xum} yields
\begin{align}
     \omega'&=\frac{j\rho}{2}\sin^2(2u),\notag\\
     \omega&=\frac{\rho^2}{j}\left[\frac{j^2}{4}\sin^2(2u)-u'^2\right],\notag\\
     k_{,\rho}&=\rho\left[\frac{j^2}{4}\sin^2(2u)-u'^2\right],\qquad k_{,z}=0.
     \label{eq:semiomega}
\end{align}
Differentiating the expression for \(\omega\) and using Eq. \eqref{eq:semiode} recovers the first relation, so \(\omega\) is determined up to an additive constant. The metric then takes the form
\begin{equation}
     \dd s^2=-f(\dd t-\omega\dd\varphi)^2+
     \frac{e^{2k}(\dd\rho^2+\dd z^2)+\rho^2\dd\varphi^2}{f}.
     \label{eq:semimetric}
\end{equation}
This metric represents a member of the family of semicylindrical Einstein--Maxwell solutions obtained by Wils and Van den Bergh \cite{PWils_1984}. In their complex Ernst notation, the gravitational potential satisfies \(f-(\psi^2+\chi^2)/4-i(\epsilon-\psi\chi/2)=1\), and the electromagnetic potential is \(-\bar\xi_{\rm S}\). The metric functions depend solely on the cylindrical radius, but the electromagnetic potentials depend on the longitudinal coordinate as well.

To prove irreducibility, fix an arbitrary Killing field \(K=c_t\partial_t+c_\varphi\partial_\varphi\). The temporal-axial metric components depend solely on \(\rho\), so the gravitational differential points radially and the dual twist points longitudinally. Thus, on a connected regular radial interval, analyticity yields
\begin{equation}
     \W_K\equiv0
     \quad\Longleftrightarrow\quad
     f_K'\equiv0\quad\text{or}\quad\tau_K\equiv0.
     \label{eq:semiall}
\end{equation}
We consider these two possibilities for a regular local representative of Eq. \eqref{eq:semiode}. Using \(j^{-1}\) as the unit of length, we set \(j=1\) and impose the initial conditions \(u(1)=\pi/4\) and \(u'(1)=-1/2\). Equation \eqref{eq:semiode} then yields a unique analytic solution locally, with \(u''(1)=1/2\) and \(u'''(1)=-1/2\). It follows from Eqs. \eqref{eq:semiomega} and \eqref{eq:semimetric} that
\begin{equation}
     \left.\begin{pmatrix}
          g_{tt}'&g_{t\varphi}'&g_{\varphi\varphi}'\\
          g_{tt}''&g_{t\varphi}''&g_{\varphi\varphi}''\\
          g_{tt}'''&g_{t\varphi}'''&g_{\varphi\varphi}'''
     \end{pmatrix}\right|_{\rho=1}
     =
     \begin{pmatrix}
          2&1&3/2\\
          -6&-1&3/2\\
          24&4&0
     \end{pmatrix}.
     \label{eq:semimatrix}
\end{equation}
The matrix has determinant \(24\ne0\). Thus, no nontrivial linear combination of \(g_{tt},g_{t\varphi},g_{\varphi\varphi}\) with constant coefficients can remain constant over the radial interval: taking three derivatives of such a combination would contradict Eq. \eqref{eq:semimatrix}.

In particular, the gravitational potential
\[
     f_K=-c_t^2g_{tt}-2c_tc_\varphi g_{t\varphi}-c_\varphi^2g_{\varphi\varphi}
\]
cannot be constant for any nonzero pair \((c_t,c_\varphi)\). Hence, \(f_K'\not\equiv0\). On the other hand, if \(\tau_K\equiv0\), the direction of \(K^\flat\) in the span of \(\dd t,\dd\varphi\) would be constant. There would then exist a fixed nonzero Killing field \(b_t\partial_t+b_\varphi\partial_\varphi\) orthogonal to \(K\), giving
\[
     b_tc_tg_{tt}+(b_tc_\varphi+b_\varphi c_t)g_{t\varphi}
     +b_\varphi c_\varphi g_{\varphi\varphi}=0.
\]
This is another nontrivial constant linear combination, again contradicting Eq. \eqref{eq:semimatrix}. Thus, \(\tau_K\not\equiv0\), and Eq. \eqref{eq:semiall} gives
\begin{equation}
     \W_K\not\equiv0
     \qquad\forall(c_t,c_\varphi)\ne(0,0).
\end{equation}
Together with the curved construction with \(\sigma=-1\) and the independence of the auxiliary differentials, this establishes irreducible rank-two rotation for this semicylindrical representative. Since the determinant in Eq. \eqref{eq:semimatrix} is nonzero and depends continuously on the initial values, the same result holds for an open set of nearby initial values of \(u,u'\).

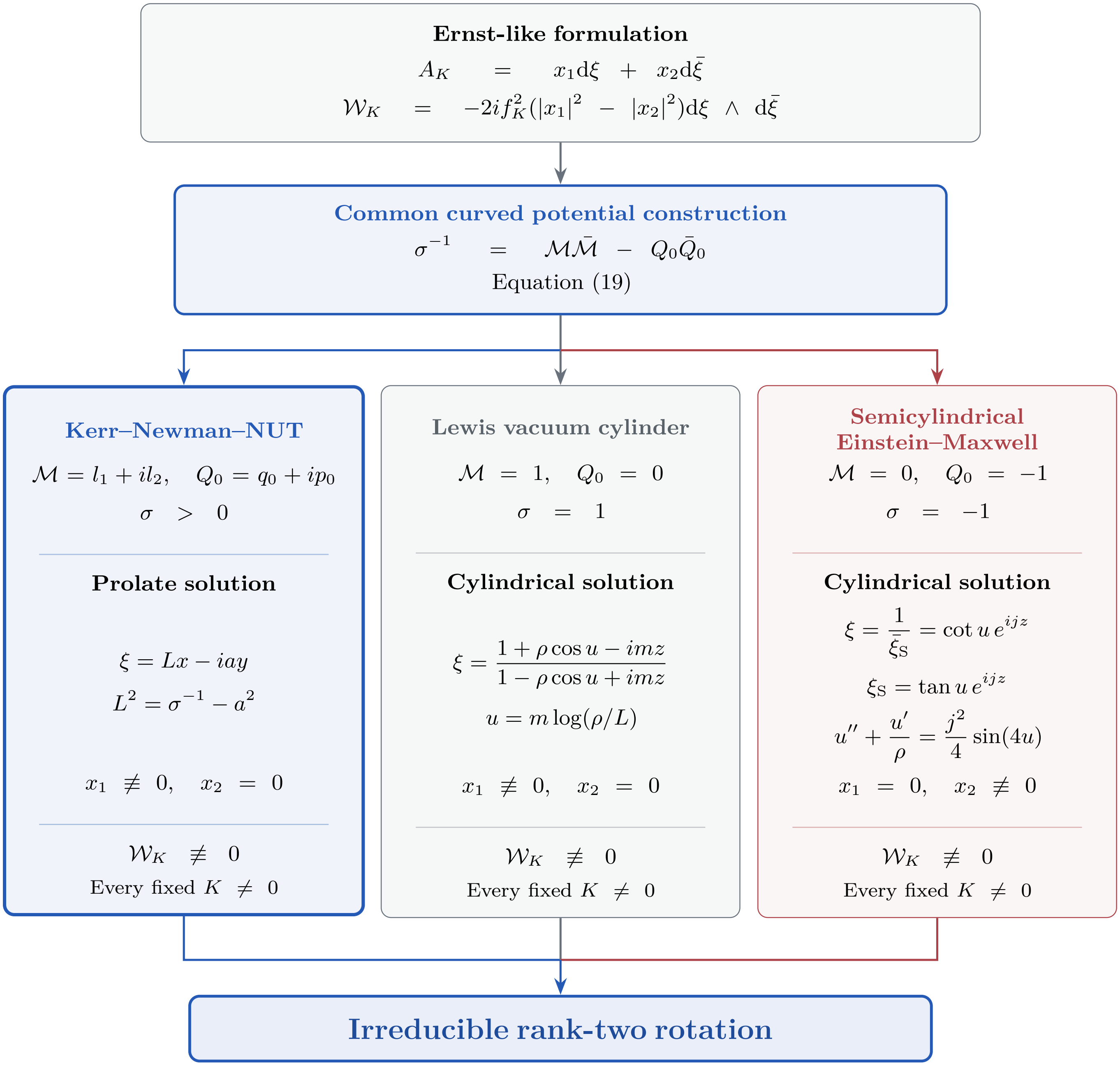
\begin{figure*}[tp]
\centering
\begingroup
\definecolor{rankblue}{HTML}{2459B5}
\definecolor{rankgray}{HTML}{69727C}
\definecolor{rankred}{HTML}{AD4249}
\resizebox{\textwidth}{!}{%
\begin{tikzpicture}[
    font=\small,
    rank panel/.style={rectangle,rounded corners=4pt,align=center,inner sep=7pt,text width=4.65cm,minimum height=6.6cm},
    rank arrow/.style={-{Stealth[length=2.4mm]},line width=.85pt,draw=rankgray},
    rank link/.style={line width=.85pt,draw=rankgray}
]

\node[draw=rankgray,fill=rankgray!5,rounded corners=4pt,align=center,text width=11.4cm,inner sep=9pt] (ernst) at (0,0)
{
    \textbf{Ernst-like formulation}\\[4pt]
    \(\displaystyle A_K=x_1\dd\xi+x_2\dd\bar\xi\)\\[5pt]
    \(\displaystyle \W_K=-2if_K^2(|x_1|^2-|x_2|^2)\dd\xi\wedge\dd\bar\xi\)
};

\node[draw=rankblue,fill=rankblue!7,rounded corners=4pt,line width=1pt,align=center,text width=10.5cm,inner sep=8pt,anchor=north] (common) at ([yshift=-6mm]ernst.south)
{
    {\color{rankblue}\bfseries Common curved potential construction}\\[4pt]
    \(\displaystyle \sigma^{-1}=\mathcal M\bar{\mathcal M}-Q_0\bar Q_0\)\\[3pt]
    Equation \eqref{eq:kerrABC}
};
\coordinate (upper) at ([yshift=-5mm]common.south);

\node[rank panel,draw=rankblue,fill=rankblue!7,line width=1.35pt,anchor=north] (kerr) at ([xshift=-5.4cm,yshift=-5mm]upper)
{
    \parbox[c][.75cm][c]{4.65cm}{\centering\color{rankblue}\bfseries Kerr--Newman--NUT}\\[3pt]
    \(\mathcal M=l_1+il_2,\quad Q_0=q_0+ip_0\)\\[5pt]
    \(\displaystyle \sigma>0\)\\[4pt]
    {\color{rankblue!40}\rule{4.15cm}{.45pt}}\\[4pt]
    \textbf{Prolate solution}\\[3pt]
    \parbox[c][2.35cm][c]{4.65cm}{\centering
        \(\displaystyle \xi=Lx-iay\)\\[7pt]
        \(\displaystyle L^2=\sigma^{-1}-a^2\)
    }\\[3pt]
    \(\displaystyle x_1\not\equiv0,\quad x_2=0\)\\[4pt]
    {\color{rankblue!40}\rule{4.15cm}{.45pt}}\\[4pt]
    \(\displaystyle \W_K\not\equiv0\)\\[3pt]
    {\footnotesize Every fixed \(K\ne0\)}
};

\node[rank panel,draw=rankgray,fill=rankgray!6,anchor=north] (lewis) at ([yshift=-5mm]upper)
{
    \parbox[c][.75cm][c]{4.65cm}{\centering\color{rankgray!85!black}\bfseries Lewis vacuum cylinder}\\[3pt]
    \(\mathcal M=1,\quad Q_0=0\)\\[5pt]
    \(\displaystyle \sigma=1\)\\[4pt]
    {\color{rankgray!40}\rule{4.15cm}{.45pt}}\\[4pt]
    \textbf{Cylindrical solution}\\[3pt]
    \parbox[c][2.35cm][c]{4.65cm}{\centering
        \(\displaystyle \xi=\frac{1+\rho\cos u-imz}{1-\rho\cos u+imz}\)\\[7pt]
        \(\displaystyle u=m\log(\rho/L)\)
    }\\[3pt]
    \(\displaystyle x_1\not\equiv0,\quad x_2=0\)\\[4pt]
    {\color{rankgray!40}\rule{4.15cm}{.45pt}}\\[4pt]
    \(\displaystyle \W_K\not\equiv0\)\\[3pt]
    {\footnotesize Every fixed \(K\ne0\)}
};

\node[rank panel,draw=rankred,fill=rankred!5,anchor=north] (semi) at ([xshift=5.4cm,yshift=-5mm]upper)
{
    \parbox[c][.75cm][c]{4.65cm}{\centering\color{rankred}\bfseries Semicylindrical\\ Einstein--Maxwell}\\[3pt]
    \(\mathcal M=0,\quad Q_0=-1\)\\[5pt]
    \(\displaystyle \sigma=-1\)\\[4pt]
    {\color{rankred!40}\rule{4.15cm}{.45pt}}\\[4pt]
    \textbf{Cylindrical solution}\\[3pt]
    \parbox[c][2.35cm][c]{4.65cm}{\centering
        \(\displaystyle \xi=\frac{1}{\bar\xi_{\rm S}}=\cot u\,e^{ijz}\)\\[5pt]
        \(\displaystyle \xi_{\rm S}=\tan u\,e^{ijz}\)\\[4pt]
        \(\displaystyle u''+\frac{u'}{\rho}=\frac{j^2}{4}\sin(4u)\)
    }\\[3pt]
    \(\displaystyle x_1=0,\quad x_2\not\equiv0\)\\[4pt]
    {\color{rankred!40}\rule{4.15cm}{.45pt}}\\[4pt]
    \(\displaystyle \W_K\not\equiv0\)\\[3pt]
    {\footnotesize Every fixed \(K\ne0\)}
};

\coordinate (lower) at ([yshift=-6mm]lewis.south);
\node[draw=rankblue,fill=rankblue!10,rounded corners=4pt,line width=1.15pt,text width=10cm,align=center,inner sep=9pt,anchor=north] (result) at ([yshift=-5mm]lower)
{
    {\color{rankblue!85!black}\large\bfseries Irreducible rank-two rotation}
};

\draw[rank arrow] (ernst.south)--(common.north);
\draw[rank link] (common.south)--(upper);
\draw[rank arrow,draw=rankblue] (upper)-|(kerr.north);
\draw[rank arrow] (upper)--(lewis.north);
\draw[rank arrow,draw=rankred] (upper)-|(semi.north);
\draw[rank link,draw=rankblue] (kerr.south)|-(lower);
\draw[rank link] (lewis.south)--(lower);
\draw[rank link,draw=rankred] (semi.south)|-(lower);
\draw[rank arrow,draw=rankblue] (lower)--(result.north);

\end{tikzpicture}%
}
\endgroup
\caption{The Kerr--Newman--NUT family, Lewis vacuum cylinder, and semicylindrical Einstein--Maxwell representative share a curved potential construction: all follow from Eq. \eqref{eq:kerrABC} with different parameter choices and auxiliary-variable solutions. The projections are for the temporal reduction, using \(\xi_{\rm S},\bar\xi_{\rm S}\) in the semicylindrical case. In all three cases, \(\W_K\not\equiv0\) for every fixed nonzero Killing field. Together with the curved construction, this establishes irreducible rank-two rotation.}
\label{fig:rankclassification}
\end{figure*}

Figure \ref{fig:rankclassification} shows how the Kerr--Newman--NUT family, the Lewis vacuum cylinder, and the semicylindrical Einstein--Maxwell representative are related. Each arises from the algebraic construction in Eq. \eqref{eq:kerrABC} by choosing different parameters and solving for the auxiliary variables. All three meet the irreducibility condition despite differences in their spacetime geometries and, for the semicylindrical representative, in the sign of \(\sigma\). The next subsection examines an example that does not meet this condition.

\subsection{The ModMax black string}\label{sec:string}

The temporal-axial part of the rotating ModMax black string of Ref. \cite[Eq. (2.13)]{Bakhtiarizadeh:2023mhk} is
\begin{equation}
     -f(x)(\Xi\dd t-a\dd\varphi)^2+
     \ell^2x^2(\Xi\dd\varphi-a\dd t/\ell^2)^2,
     \label{eq:string}
\end{equation}
where \(x\) is the radial coordinate in units of the AdS length \(\ell\), and \(\Xi^2=1+a^2/\ell^2\). We introduce the local constant change of the Killing coordinates
\[
     t'=\Xi t-a\varphi,\qquad
     \varphi'=\Xi\varphi-\frac{a}{\ell^2}t.
\]
In the new coordinates, equation \eqref{eq:string} takes the form \(-f(x)\dd t'^2+\ell^2x^2\dd\varphi'^2\). The Killing field is then \(K=\partial_{t'}=\Xi\partial_t+\frac{a}{\ell^2}\partial_\varphi\), with metric dual \(K^\flat=-f(x)\dd t'\). It follows that
\[
    K^\flat\wedge\dd K^\flat=0,\qquad
     \tau_K=0,\qquad \W_K=0.
\]
Thus, the ModMax black string fails to meet Definition \ref{def:rotation}, regardless of whether its original temporal and axial reductions are of gravitational rank two.

To illustrate this distinction, we consider a fixed Killing field \(K=c'_t\partial_{t'}+c'_\varphi\partial_{\varphi'}\). Its gravitational differential and associated three-form are 
\[
\begin{aligned}
     \dd f_K&=[(c'_t)^2f_{,x}-2\ell^2(c'_\varphi)^2x]\dd x,\notag\\
     K^\flat\wedge\dd K^\flat&=c'_tc'_\varphi\ell^2(x^2f_{,x}-2xf)
     \dd t'\wedge\dd x\wedge\dd\varphi'.
\end{aligned}
\]
In the Einstein--ModMax solution, the function \(f\) takes the form \(f=x^2-\mu/x+\nu/x^2\), with \(\mu\) and \(\nu\) denoting the mass and charge coefficients, respectively \cite{Bakhtiarizadeh:2023mhk}. It follows that \(x^2f_{,x}-2xf=3\mu-\frac{4\nu}{x}\). When \(a\ne0\) and \((\mu,\nu)\ne(0,0)\), neither the gravitational differential nor the dual twist vanishes identically for either of the original Killing fields,
\[
\begin{aligned}
     \partial_t&=\Xi\partial_{t'}-\frac{a}{\ell^2}\partial_{\varphi'},\\
     \partial_\varphi&=-a\partial_{t'}+\Xi\partial_{\varphi'}.
\end{aligned}
\]
The gravitational differentials point radially, while the dual twists lie in the longitudinal direction. Thus neither \(\W_{\partial_t}\) nor \(\W_{\partial_\varphi}\) vanishes identically. Nevertheless, \(\W_{\partial_{t'}}=0\) along the fixed Killing direction \(\partial_{t'}\), which excludes irreducible rank-two rotation.

Because the azimuthal coordinate is periodically identified, the transformation of the Killing coordinates is valid only locally. The result therefore applies to the local gravitational–dual-twist rank and remains compatible with a nonzero conserved angular momentum.


\begin{table*}[t]
\centering
\caption{Gravitational rank in the temporal and axial reductions and irreducible rank-two rotation in the Killing plane. The ranks refer to generic points of the regular domains considered in the text. A dash indicates that the corresponding rank or curved construction is not needed to exclude the solution. The semicylindrical entry refers to the representative established in Sec. \ref{sec:semicylinder}.}
\label{tab:catalogue}
\small
\setlength{\tabcolsep}{3pt}
\renewcommand{\arraystretch}{1.30}
\begin{tabular}{@{}lcc lcc@{}}
\hline\hline
\textbf{Solution} & \shortstack{\textbf{Temporal}\\\textbf{rank}} & \shortstack{\textbf{Axial}\\\textbf{rank}} & \textbf{Gravitational--dual-twist wedge} & \shortstack{\textbf{Curved}\\\(\sigma\)} & \shortstack{\textbf{Irreducible}\\\textbf{rank two}} \\
\hline
\parbox[t]{.29\textwidth}{\raggedright \textbf{Kerr--Newman--NUT}, including Kerr, Kerr--Newman and Kerr--NUT \cite{Bixano:2026xum,Kerr:1963ud,Newman:1965my,Griffiths:2005qp,Bixano:2026olh}}
& 2 & 2 & \parbox[t]{.32\textwidth}{\raggedright \(\W_K\not\equiv0\) for every fixed \(K\ne0\), on the branch \(a\ne0\), \(L>0\).} & \(>0\) & \textbf{Yes} \\
\parbox[t]{.29\textwidth}{\raggedright Lewis vacuum cylinder, Lewis class \cite{MFAdaSilva_1995}}
& 2 & 2 & \parbox[t]{.32\textwidth}{\raggedright \(\W_K\not\equiv0\) for every fixed \(K\ne0\).} & 1 & Yes \\
\parbox[t]{.29\textwidth}{\raggedright Semicylindrical Einstein--Maxwell, selected representative \cite{PWils_1984}}
& 2 & 2 & \parbox[t]{.32\textwidth}{\raggedright \(\W_K\not\equiv0\) for every fixed \(K\ne0\).} & \(-1\) & Yes \\
\hline
\parbox[t]{.29\textwidth}{\raggedright Schwarzschild and Reissner--Nordstr\"om, including ModMax charge \cite{Bixano:2026xjg,Bixano:2026gjh,Flores-Alfonso:2020euz}}
& 1 & 1 & \parbox[t]{.32\textwidth}{\raggedright One temporal harmonic \(\s\).} & --- & No \\
\parbox[t]{.29\textwidth}{\raggedright Taub--NUT and Taub--NUT--ModMax \cite{Taub:1950ez,Newman:1963yy,BallonBordo:2020jtw,Bixano:2026gjh}}
& 1 & --- & \parbox[t]{.32\textwidth}{\raggedright One temporal harmonic \(\s\), with nonzero dual twist.} & --- & No \\
\parbox[t]{.29\textwidth}{\raggedright Temporal Maxwell and ModMax branches with a scalar \cite{Bixano:2026xjg,Bixano:2026gjh}}
& \(\leq1\) & --- & \parbox[t]{.32\textwidth}{\raggedright One temporal harmonic \(\s\).} & --- & No \\
\parbox[t]{.29\textwidth}{\raggedright Dilatonic ModMax branch \cite{Bixano:2026uqk}}
& 1 & --- & \parbox[t]{.32\textwidth}{\raggedright One temporal harmonic \(\s\).} & --- & No \\
\parbox[t]{.29\textwidth}{\raggedright Collinear extremal ModMax multiblack holes \cite{Bokulic:2025usc,Bixano:2026gjh}}
& 1 & 1 & \parbox[t]{.32\textwidth}{\raggedright One temporal harmonic \(\s\).} & --- & No \\
\parbox[t]{.29\textwidth}{\raggedright Melvin and Schwarzschild--Melvin--ModMax \cite{Barrientos:2024umq}}
& 1 & 1 & \parbox[t]{.32\textwidth}{\raggedright \(\tau_{\partial_t}=\tau_{\partial_\varphi}=0\).} & --- & No \\
\parbox[t]{.29\textwidth}{\raggedright Dyonic ModMax C-metric \cite{Barrientos:2022bzm}}
& 1 & 1 & \parbox[t]{.32\textwidth}{\raggedright \(\tau_{\partial_t}=\tau_{\partial_\varphi}=0\).} & --- & No \\
\parbox[t]{.29\textwidth}{\raggedright Lewis vacuum cylinder, Weyl class \cite{Costa:2019loe}}
& --- & --- & \parbox[t]{.32\textwidth}{\raggedright A fixed locally hypersurface-orthogonal Killing direction.} & --- & No \\
\parbox[t]{.29\textwidth}{\raggedright Melvin--Bonnor--swirling--ModMax \cite{Barrientos:2024umq,Bixano:2026gjh}}
& --- & 1 & \parbox[t]{.32\textwidth}{\raggedright One axial harmonic \(\s=\log(\rho/L)\).} & --- & No \\
\parbox[t]{.29\textwidth}{\raggedright Schwarzschild exterior in a swirl, vacuum and ModMax \cite{VacSwirl,Bixano:2026gjh}}
& --- & 1 & \parbox[t]{.32\textwidth}{\raggedright One axial harmonic \(\s=\s_{\rm m}\).} & --- & No \\
\parbox[t]{.29\textwidth}{\raggedright ModMax black string, rotating nontrivial branch \cite{Bakhtiarizadeh:2023mhk}}
& 2 & 2 & \parbox[t]{.32\textwidth}{\raggedright \(\tau_K=0\) for \(K=\Xi\partial_t+(a/\ell^2)\partial_\varphi\).} & --- & No \\
\hline\hline
\end{tabular}
\end{table*}

\section{Conclusions}

The Ernst-like one-forms \(A,B,C\) distinguish nonzero dual twist, gravitational rank two, and irreducible rank-two rotation. For a non-null Killing field \(K\), \(A_K\wedge\bar A_K\ne0\) shows that the gravitational differential and dual twist are independent. Irreducibility requires \(\W_K\not\equiv0\) for every fixed nonzero \(K\) in the Killing plane. The second requirement is a curved construction with \(\sigma\ne0\) and \(\dd\xi\wedge\dd\bar\xi\not\equiv0\). Neither condition assumes asymptotic flatness.

As Fig. \ref{fig:rankclassification} shows, the Kerr--Newman-NUT family, the Lewis vacuum cylinder, and a semicylindrical Einstein--Maxwell solution follow from Eq. \eqref{eq:kerrABC} before the restrictions are imposed, with \(\sigma^{-1}=\mathcal M\bar{\mathcal M}-Q_0\bar Q_0\). The branch solution yields Kerr--Newman--NUT, the cylindrical solution in the vacuum sector \(Q_0=0\) yields the Lewis class, and the change of auxiliary variables in Sec. \ref{sec:semicylinder} yields the semicylindrical solution for \(\mathcal M=0\), \(Q_0=-1\). The first two have \(\sigma>0\), while the third has \(\sigma=-1\). They thus represent distinct sectors of a common algebraic construction, not a single curved geometry.

For the regular rotating Kerr--Newman--NUT solution, the Lewis class, and the semicylindrical representative, \(\W_K\not\equiv0\) for every fixed nonzero Killing field. This, together with their curved constructions, establishes irreducible rank-two rotation. The two cylindrical examples show that even when metric functions depend on one coordinate, the gravitational differential and dual twist can be independent, yielding gravitational rank two.

Solutions from a single real harmonic \(\s\) fail the gravitational wedge test in the corresponding Killing reduction even if the dual twist or metric function \(\omega\) is nonzero. The static dyonic ModMax C-metric is excluded because both temporal and axial dual twists vanish. For the ModMax black string, both original Killing reductions have gravitational rank two, but a fixed mixed Killing field has zero dual twist. A nonzero aligned Maxwell field has a nonzero electromagnetic wedge in the regular principal geometry of the Pleba\'nski--Demia\'nski family. Thus electromagnetic alignment and gravitational irreducibility are distinct.

Table \ref{tab:catalogue} summarizes the solutions studied. Three examples satisfy both requirements of Definition \ref{def:rotation}, each remaining example admits a fixed nonzero Killing field with \(\W_K\equiv0\). The Ernst-like formulation allows direct classification without relying solely on the metric’s coordinate dependence.

\begin{acknowledgments}
This work was also partially supported by SECIHTI M\'exico under grants SECIHTI CBF-2025-G-1720 and CBF-2025-G-176.
\end{acknowledgments}

\section*{Data Availability Statement}
This article presents entirely theoretical research. No datasets were generated or analyzed during the current study.

\bibliographystyle{elsarticle-harv} 
\bibliography{Bibliografia}

\end{document}